\documentclass[aps,prb,reprint,superscriptaddress]{revtex4-2}

\usepackage{amsmath,amssymb,bm}
\usepackage{braket}
\usepackage{graphicx}
\usepackage{xcolor}
\usepackage[normalem]{ulem}
\usepackage[colorlinks=true,linkcolor=blue,citecolor=blue]{hyperref}
\graphicspath{{figures_paper/}}

\newcommand{\Tr}{\operatorname{Tr}}

\begin{document}
	\title{Scarring beyond periodic orbits in quasiperiodically driven many-body systems}
	
	\author{Harald Schmid}
	\thanks{h.schmid@tum.de}
	\affiliation{Technical University of Munich, TUM School of Natural Sciences, Physics Department, 85748 Garching, Germany}
	\affiliation{Munich Center for Quantum Science and Technology (MCQST), Schellingstr. 4, 80799 M\"unchen, Germany}
	
	\author{Bastien Lapierre}
	\thanks{bastien.lapierre@phys.ens.fr}
	\affiliation{Philippe Meyer Institute, Physics Department, \'Ecole Normale Sup\'erieure (ENS), Universit\'e PSL, 24 rue Lhomond, F-75231 Paris, France}
	
	\date{\today}
	
	\begin{abstract}
		Quantum scars are commonly tied to eigenstates and to periodic orbits. We ask whether either is required. To answer it, we study a chaotic, quasiperiodically driven spin chain, which has no eigenstates and whose classical limit hosts unstable orbits of interaction-suppressing spin configurations that never close, but return arbitrarily close. A quantum state initialized on such an orbit heats to infinite temperature: its entanglement becomes maximal and its local observables thermalize. Nevertheless, its return probability remains enhanced over generic states, most strongly at the near-returns of the drive phase. We derive a many-body scar factor from the classical dynamics, which qualitatively captures this enhancement over the Haar value.
	\end{abstract}
	
	\maketitle
	
	\section{Introduction}
	\label{sec:intro}
	
	In a chaotic system, a quantum state initialized on a returning orbit can remember its initial condition long after the classical motion has forgotten it~\cite{heller_bound-state_1984,berry_quantum_1989,kaplan_scars_1999}. This phenomenon, quantum scarring, was first found in single-particle systems~\cite{mcdonald_spectrum_1979,heller_bound-state_1984}. In the original sense, scars are \textit{eigenstates} with enhanced density around unstable \textit{periodic} orbits of the classical dynamics~\cite{heller_bound-state_1984}. Typical eigenstates of a chaotic system, by contrast, look featureless~\cite{berry_regular_1977}.
	
	In many-body systems, the notion of scarring has been extended to a broader class of eigenstates. Quantum many-body scars are special, non-thermal eigenstates, typically of constrained many-body dynamics such as the PXP model, which show persistent revivals in local observables~\cite{bernien_probing_2017,turner_weak_2018,serbyn_quantum_2021,moudgalya_quantum_2022,choi_emergent_2019,kerschbaumer_quantum_2025,russomanno_weak_2022}. Often, these are rooted in \textit{stable} periodic orbits of a variational, projected dynamics~\cite{serbyn_quantum_2021,ho_periodic_2019,turner_correspondence_2021,michailidis_slow_2020,hallam_embedding_2023,ren_scarfinder_2025,petrova_finding_2025,petrova_periodic_2026,lerose_theory_2025,omiya_quantum_2025,muller_semiclassical_2024}. Periodic driving has been used to control many-body scars~\cite{bluvstein_controlling_2021,maskara_discrete_2021,mizuta_exact_2020,sugiura_many-body_2021,pai_dynamical_2019,mukherjee_collapse_2020,hudomal_driving_2022,giudici_unraveling_2024,zhao_quantum_2020,ljubotina_tangent_2024}, while stable many-body periodic orbits can be used to engineer prethermalization~\cite{wang_from_2026}.
	
	Recently, scars based on \textit{unstable} periodic orbits (dubbed genuine) have been established in many-body systems: in Bose-Hubbard systems~\cite{Hummel2023}, in spin chains and spinor condensates~\cite{pizzi_genuine_2025,evrard_quantum_2024,evrard_scars_2024} and in frustrated magnets~\cite{pizzi_unstable_2025}. 
	Out of equilibrium, one of us has shown that such many-body scars also occur under periodic driving~\cite{schmid_genuine_2026}. Genuine Floquet scarring shows up in anomalously enhanced overlaps with Floquet states, persists far beyond the high-frequency regime and includes $\pi$-scars without a static counterpart. Driven scars are also known in single-particle systems~\cite{kus_quantum_1991,dariano_classical_1992,virovlyansky_manifestation_2005,mondal_dynamical_2021}.
	
	All of these scars rely on eigenstates and unstable periodic orbits. Periodicity appears essential: a quantum state on such an orbit returns after every period with the same phase, so that successive returns self-interfere constructively. This allows its semiclassical quantization \`a la Bohr--Sommerfeld, which gives the quantum levels on which scarred states concentrate~\cite{heller_bound-state_1984,kaplan_scars_1999,berry_quantum_1989}. A common scarring criterion states that a scar forms if the level broadening set by the Lyapunov exponent remains smaller than the level spacing set by the orbit frequency. For aperiodic dynamics, the returns carry different phases and the levels become dense in frequency, which seems to prevent scarring in the original sense.
	
\begin{figure*}[t]
		\centering
		\includegraphics[width=\textwidth]{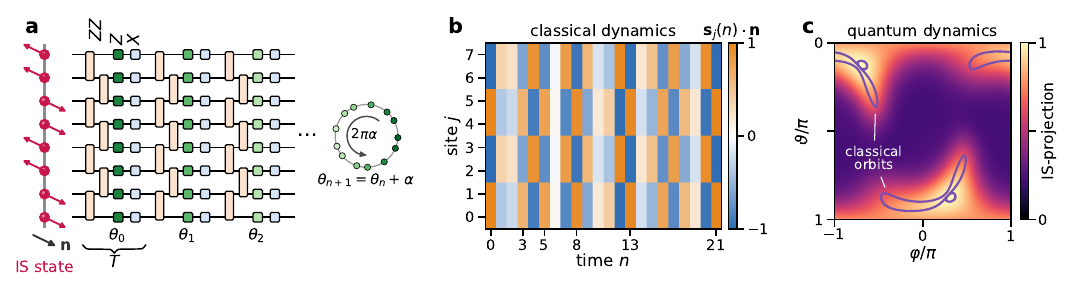}
		\caption{\textbf{a} Interaction-suppressing (IS) state as the initial state of a quasiperiodic circuit of the mixed-field Ising model (time $n$ from left to right). The longitudinal-field layer (green colors) advances quasiperiodically with the inverse golden ratio $\alpha$ per cycle $T$.
			\textbf{b} Classical dynamics of the IS state. All spins precess independently under the drive (shown is the projection on the IS axis $\mathbf{n}$). \textbf{c} Quantum dynamics of the IS$^*$ state. The long-time projection $\bar Q$ over the manifold of IS states with direction $\mathbf n$, normalized to its maximum, is enhanced along the classical orbit of the torus state $\pm\mathbf s^*(\theta)$ (violet). Parameters (all figures unless stated): $JT=0.4$, $h_x=1.6875$, $a=-2.64275$, $b=4.75$, $\theta_0=0.137$; \textbf{b} $L=8$, $JT=0.8$, $b=1$; \textbf{c} $L=16$, $n\in [6765,10946]$. Numerical construction of the torus state from the rotation axis of $2584$ steps of $\mathbf Q$.}
		\label{fig:concept}
	\end{figure*}

	Here, we show that unstable \textit{quasi-returning} orbits of a chaotic, quasiperiodically driven spin chain also scar the quantum dynamics [Fig.~\ref{fig:concept}c]. Quasiperiodic and other aperiodic drives have attracted broad interest for nonequilibrium phases beyond the Floquet paradigm~\cite{zhao_temporal_2023,lapierre_fine_2020,crowley_topological_2019,schmid_self-similar_2025,peng_time-quasiperiodic_2018,dumitrescu_logarithmically_2018,else_long-lived_2020,zhao_floquet_2019,long_nonadiabatic_2021,zhao_random_2021,mori_rigorous_2021,yan_prethermalization_2024,peng_moment-selective_2026,lee_spectral_2026,he_experimental_2025,liu_prethermalization_2026,zhou_emergent_2026,ye_2026_geometrictheoryquasiperiodicallydriven,agrawal2026quantumstaterevivalstime,anisur_dissipation_2026}, and quasiperiodically driven scars in the PXP model, specifically~\cite{dutta_prethermalization_2025}. While quantum states on stable invariant tori are well understood~\cite{percival_regular_1973,berry_regular_1977,ketzmerick_new_2000,backer_flooding_2005,backer_regular_2008}, genuine scars of an unstable quasiperiodic orbit have, to the best of our knowledge, not been identified. A quasiperiodically driven system has no Floquet quasienergy spectrum~\cite{crowley_topological_2019}, so scarring must be defined through the dynamics, as in related time-domain formulations of single-particle scars~\cite{kaplan_heller_measuring_1998,dittrich_time-domain_2009,tomiya_periodic_2019}.
	
	We study the quasiperiodic dynamics of special interaction-suppressing (IS) states far from the high-frequency regime~\cite{Abanin2015,Mori2016,KUWAHARA201696}, where generic driven systems heat to infinite temperature~\cite{dalessio_long-time_2014,ponte_many-body_2015}: their local observables thermalize and entanglement reaches the maximal volume-law value. Yet, the return probability, a global observable, remains enhanced and keeps a memory of the initial state. The quasiperiodic structure shows up as revivals at the near-returns of the drive phase. After introducing the model [Sec.~\ref{sec:model}], we show how the scar is anchored in the classical dynamics of IS states [Sec.~\ref{sec:classical}]. Their orbits are unstable invariant tori, whose near-returns take the role of the period. We semiclassically derive their scar factor, which predicts the fidelity enhancement. We then establish scarring in the quantum many-body dynamics and compare it with this prediction [Sec.~\ref{sec:mb}].
	
	\section{Model}
	\label{sec:model}
	
	We consider discrete dynamics $\ket{\psi(n+1)}=U_n\ket{\psi(n)}$ with integer times $n$ under the kicked Ising chain
	\begin{align}
		U_n &= \exp\left[-i \frac{T }{2} \sum_j h_x X_j\right]
		\notag
		\\
		&\times
		\exp\left[-i \frac{T}{2} \sum_j \left(J Z_jZ_{j+1}+\phi(\theta_n) Z_j\right)\right],
		\label{eq:QP_drive}
	\end{align}
	where $X_j$ and $Z_j$ are Pauli operators at sites $j=1,\dots,L$, and periodic boundary conditions are assumed. The longitudinal field $\phi(\theta)=a+b\cos(2\pi \theta)$ is modulated via the quasiperiodic sequence $\theta_{n+1}=\theta_n+\alpha$ with the inverse golden ratio $\alpha=(\sqrt{5}-1)/2$ [Fig.~\ref{fig:concept}a]. The unitary~\eqref{eq:QP_drive} commutes with translations and spatial inversion for all $n$. We therefore work in the sector of zero momentum and even inversion parity with Hilbert-space dimension $D$ and project all initial states onto it. For $b=0$ the circuit is periodic, and Eq.~\eqref{eq:QP_drive} reduces to the chaotic Floquet Ising chain~\cite{schmid_genuine_2026}. The circuit consists only of single-qubit and two-qubit gates, and is therefore well-suited for implementation on digital quantum processors~\cite{sieberer_digital_2019,zhang_many-body_2023}. We fix the Ising coupling $J=1$ and tune the static field $a$ and the drive period $T$. The parameters are given in the caption of Fig.~\ref{fig:concept}.
	
	\section{Classical dynamics}
	\label{sec:classical}
	
	In the classical limit of large spins, Eq.~\eqref{eq:QP_drive} becomes the discrete-time Landau--Lifshitz map~\cite{Howell2019}
	\begin{align}
		\mathbf{s}_j(n+1)=\mathbf{R}_x[h_xT]\,\mathbf{R}_z\big[\phi(\theta_n)T\big]\,
		\mathbf{R}_z\big[h^{\mathrm{ex}}_j(n)T\big]\,\mathbf{s}_j(n).
		\label{eq:classical_map}
	\end{align}
	Here, $\mathbf{R}_{x,z}[\varphi]$ are rotation matrices by an angle $\varphi$ around the $x$- or $z$-axis, and $h^{\mathrm{ex}}_j(n)=J\big(s^z_{j-1}(n)+s^z_{j+1}(n)\big)$ is the classical exchange field.
	
	We consider special interaction-suppressing (IS) spin configurations,
	\begin{equation}
		\{\mathbf{s}_j(0)\}_\mathrm{IS}=(+\mathbf{n},+\mathbf{n},-\mathbf{n},-\mathbf{n},+\mathbf{n},+\mathbf{n},\dots),
		\label{eq:IS_state}
	\end{equation}
	where $\mathbf n$ is a direction on the Bloch sphere [initial state of the circuit in Fig.~\ref{fig:concept}a]. In this N\'eel-type pattern with a four-site unit cell, the two neighbors of every spin point in opposite directions, so that all exchange fields cancel. This remains true at all times, since all spins are rotated collectively by the single-spin rotation matrix
	\begin{equation}
		\mathbf{Q}(\theta_n)=\mathbf{R}_x[h_xT]\,\mathbf{R}_z[\phi(\theta_n)T]
		\label{eq:Q}
	\end{equation}
	and thus precess independently. The dynamics then reads
	\begin{equation}
		\mathbf{s}_j(n)=\mathbf{Q}(\theta_{n-1})\cdots\mathbf{Q}(\theta_0)\,\mathbf{s}_j(0).
		\label{eq:single_spin_dyn}
	\end{equation}
	Figure~\ref{fig:concept}b shows the quasiperiodic classical dynamics of an IS state, with quasi-returns of the $++--$ pattern at the Fibonacci times $n=3,5,8,13,21$. We explain this structure below.
	
	\subsection{Quasiperiodic orbits}
	
	To understand the precession, we consider the single-spin dynamics of Eq.~\eqref{eq:single_spin_dyn}. Consider first the Floquet case $b=0$, where the single-spin rotation matrix is fixed. The spin then precesses about a fixed axis $\mathbf h$ by the angle $\omega$ per drive period, with orbit period $T_s=2\pi T/\omega$. In a fixed frame $\mathbf E$ with $z$-axis along $\mathbf h$, the rotation becomes $\mathbf E^{T}\mathbf Q\,\mathbf E=\mathbf R_z[\omega]$, and the rotation axis solves the Floquet equation $\mathbf Q\,\mathbf h=\mathbf h$. A spin parallel to this axis is a fixed point, while a spin orthogonal to it traces a circle.
	
\begin{figure}[t]
		\centering
		\includegraphics[width=\columnwidth]{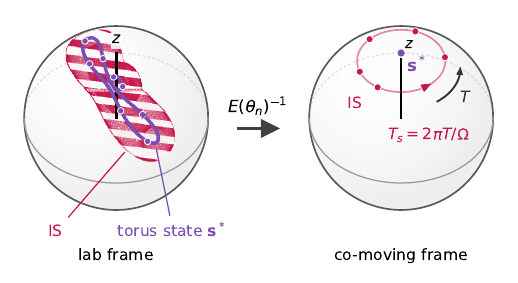}
		\caption{Classical single-spin dynamics under the quasiperiodic drive. A generic classical orbit covers a finite area (crimson) in the lab frame. A quasiperiodically co-moving frame unwinds the trajectory into a periodic one with frequency $\Omega$. The torus state $\mathbf s^*$ (violet) moves on an invariant torus and is a fixed point in the co-moving frame. Parameters: as in Fig.~\ref{fig:concept}.}
		\label{fig:torus}
	\end{figure}

	In the quasiperiodic case, the rotation changes from step to step. A generic single-spin orbit then covers a band of finite area on the Bloch sphere [Fig.~\ref{fig:torus}]. Motivated by the Floquet case, we define a quasiperiodically co-moving frame
	\begin{equation}
		\mathbf E^{T}(\theta+\alpha)\,\mathbf Q(\theta)\,\mathbf E(\theta)=\mathbf R_z[\Omega],
		\label{eq:comoving}
	\end{equation}
	with a rotation $\mathbf E(\theta)$, which smoothly follows the drive phase. The transformed spin $\tilde{\mathbf s}(n)=\mathbf E^{T}(\theta_n)\,\mathbf s(n)$ evolves as $\tilde{\mathbf s}(n+1)=\mathbf R_z[\Omega]\,\tilde{\mathbf s}(n)$. Thus, in the co-moving frame, the trajectory is again periodic about a fixed axis with frequency $\Omega$ and orbit period $T_s=2\pi T/\Omega$. For small $h_xT$ and $aT$, we find (Appendix~\ref{app:Omega})
	\begin{equation}
		\cos\frac{\Omega_0}{2}\simeq \cos\frac{J_0(A)\,h_xT}{2}\,\cos\frac{aT}{2},
		\label{eq:Omega0}
	\end{equation}
	where $A=bT/(2\sin\pi\alpha)$ and $J_0$ is the zeroth-order Bessel function. The co-moving frame exists if the quasiperiodic cocycle $\mathbf Q(\theta)$ is reducible, which is proven for drives close to a constant rotation and almost all rotation numbers~\cite{eliasson_floquet_1992,krikorian_global_2001} and which we assume here.
	
	\begin{table}[t]
		\caption{Single-spin dynamics under the periodic (Floquet) and the quasiperiodic drive.}
		\label{tab:floquet_qp}
		\begin{ruledtabular}
			\begin{tabular}{lll}
				& Floquet ($b=0$) & quasiperiodic\\
				\hline
				rotation axis & $\mathbf h$ (fixed) & $\mathbf s^*(\theta_n)$ (moving)\\
				frame & fixed, $\mathbf E$ & co-moving, $\mathbf E(\theta_n)$\\
				field-parallel & fixed point & torus state\\
				field-orthogonal & circle $\perp\mathbf h$ & circle $\perp\mathbf s^*(\theta_n)$\\
				frequencies & $\omega$ & $2\pi k\alpha+m\Omega$, $m=0,\pm1$\\
				returns, IS$^*$ & every step & $\Vert n\alpha\Vert\approx0$\\
				returns, IS & after $T_s$ & $\Vert n\alpha\Vert\approx0$, $\Vert n\Omega/2\pi\Vert\approx0$\\
			\end{tabular}
		\end{ruledtabular}
	\end{table}
	
	The precession axis defines the torus state $\mathbf s^*(\theta)$ via
	\begin{equation}
		\mathbf s^*(\theta+\alpha)=\mathbf Q(\theta)\,\mathbf s^*(\theta).
		\label{eq:torus}
	\end{equation}
	This is the quasiperiodic counterpart of the Floquet equation $\mathbf Q\,\mathbf h=\mathbf h$. The torus state plays the role of the field-parallel state: in the co-moving frame it is a fixed point, while in the lab frame it moves on an invariant torus [Fig.~\ref{fig:torus}]. It is along this torus that the quantum dynamics is scarred [Fig.~\ref{fig:concept}c, Sec.~\ref{sec:mb}]. Table~\ref{tab:floquet_qp} summarizes these correspondences.
	
	The generic spin dynamics contains the characteristic frequencies
	\begin{equation}
		\nu_{k,m}=2\pi k\alpha+m\Omega
		\label{eq:charac_freq}
	\end{equation}
	with $m=0,\pm 1$. The torus state has only $m=0$. These frequencies set the quasi-returns. A generic IS configuration returns in the lab frame for $\Vert n\alpha\Vert\approx0$ and $\Vert n\Omega/2\pi\Vert\approx0$, where $\Vert x\Vert$ is the distance of $x$ to the nearest integer. In the co-moving frame, it precesses with $\Omega$ [Fig.~\ref{fig:decorrelator}a]. We define the IS$^*$ configuration
	\begin{equation}
		\{\mathbf{s}_j(0)\}_\mathrm{IS^*}=(+\mathbf{s}^*,+\mathbf{s}^*,-\mathbf{s}^*,-\mathbf{s}^*,+\mathbf{s}^*,+\mathbf{s}^*,\dots),
		\label{eq:ISstar_state}
	\end{equation}
	which corresponds to the torus state at the initial drive phase, $\mathbf{s}^*=\mathbf{s}^*(\theta_0)$. In the lab frame, it returns for $\Vert n\alpha\Vert\approx0$, most closely at the Fibonacci times [Fig.~\ref{fig:concept}b]. In contrast, a generic spin configuration loses memory of its initial state within a few drive periods.
	
	\subsection{Stability analysis}
	
\begin{figure}[t]
		\centering
		\includegraphics[width=\columnwidth]{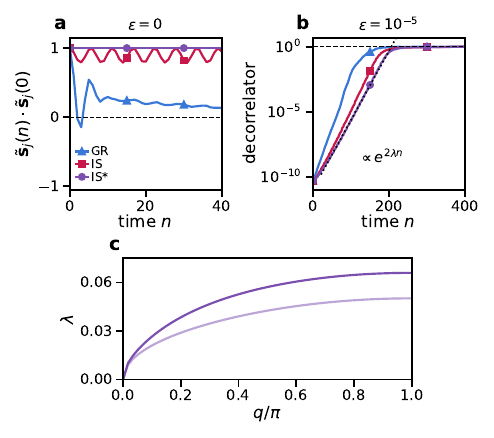}
		\caption{Classical dynamics of IS$^*$, nearby IS states and generic random spin configurations (GR). \textbf{a} Projection of each spin on its initial direction in the co-moving frame, without perturbation. \textbf{b} Decorrelator between the unperturbed and the perturbed trajectory. Dotted: exponential fit. \textbf{c} Lyapunov spectrum of the torus versus the Bloch momentum of the four-site unit cell. Exponents of the linearized dynamics, both branches. Parameters: $L=100$, $\epsilon=10^{-5}$; fit $\lambda=0.061$ (IS$^*$).}
		\label{fig:decorrelator}
	\end{figure}

	The IS and IS$^*$ orbits are, however, classically unstable. A small perturbation of size $\epsilon$ away from it grows exponentially with a positive Lyapunov exponent, $|\delta\mathbf s_j(n)|\sim\epsilon\, e^{\lambda n}$. We monitor this by the decorrelator between the unperturbed trajectory $\mathbf s_j(n)$ and the perturbed one $\mathbf s'_j(n)$,
	\begin{equation}
		d(n)=\frac{1}{L}\sum_j\big[1-\mathbf{s}_j(n)\cdot\mathbf{s}'_j(n)\big],
		\label{eq:decorrelator}
	\end{equation}
	which is frame independent, with $d\to1$ for uncorrelated spins. For IS$^*$ it grows exponentially and saturates after a few hundred drive periods [Fig.~\ref{fig:decorrelator}b]. This mirrors generic spin configurations, which evolve chaotically under Eq.~\eqref{eq:classical_map}, with a decorrelator that grows faster.
	
	To quantify the instability, we calculate the Lyapunov spectrum by linearizing the dynamics around the quasiperiodic orbit (Appendix~\ref{app_lyapunov}). The Lyapunov exponents are labeled by a Bloch momentum $q$ of the four-site unit cell. Each momentum has four modes, whose exponents come in pairs $\pm\lambda_{q,1}$ and $\pm\lambda_{q,2}$, each appearing twice; they form the two branches of Fig.~\ref{fig:decorrelator}c. The exponents are largest at $q=\pi$ and vanish at $q=0$.
	
	\subsection{Quasiperiodic scar factor}
	\label{sec:heller}
	
	We now estimate the scarring strength of a quasiperiodic orbit by a semiclassical argument, which we first recall for an unstable \textit{periodic} orbit \cite{kaplan_scars_1999}. A quantum state launched on such an orbit returns after every period, while its overlap with the initial state decays with the Lyapunov exponent. At long times, its return probability is enhanced over that of a random state by the sum of these overlaps over all returns. In a many-body system, all unstable modes contribute. One finds for the long-time return probability~\cite{Hummel2023}
	\begin{equation}
		F_{\rm P}=\frac{f_{\rm P}}{D}=\frac{1}{D}\sum_{m=-\infty}^{\infty}\prod_{j}\frac{1}{\cosh(\lambda_{j} mT_s/T)}.
		\label{eq:heller_fP}
	\end{equation}
	The scar enhancement over the random value $1/D$ is quantified by the scar factor $f_{\rm P}\geq1$. For a single unstable mode, $f_{\rm P}\simeq\pi T/(\lambda T_s)$, which holds if the instability over one period is weak, $\lambda T_s/T\ll1$~\cite{kaplan_heller_measuring_1998}.
	
	The quasiperiodic orbit of IS$^*$ has no period, but it returns arbitrarily close to its initial direction at near-return times. We estimate the late-time fidelity of IS$^*$ by replacing the multiples of the period by these near-returns. Within the usual linear approximation, which holds up to the Ehrenfest time (Appendix~\ref{app:heller}), this gives
	\begin{equation}
		F_{\rm QP}=\frac{f_{\rm QP}}{D}=\frac{1}{D}\sum_{n=-\infty}^{\infty}v(n)\prod_{j}\frac{1}{\cosh(\lambda_{j}n)},
		\label{eq:heller_f}
	\end{equation}
	where the product runs over all positive Lyapunov exponents $\lambda_j$ of Fig.~\ref{fig:decorrelator}c, with both branches counted twice at every momentum, and
	\begin{equation}
		v(n)=\frac{1}{2^L}\left[1+\mathbf s^*(\theta_0)\cdot\mathbf s^*(\theta_0+n\alpha)\right]^L
		\label{eq:gL}
	\end{equation}
	is the classical overlap after $n$ steps. As for the periodic orbit, the scar factor $f_{\rm QP}\geq1$ is the enhancement over the random value $1/D$. Without returns, only $n=0$ contributes and $f_{\rm QP}=1$ \footnote{Equation~\eqref{eq:gL} is the overlap of a single $++--$ pattern. For the symmetry-projected IS$^*$ with $L=4M$, summing over the four translated patterns gives $v_{\rm proj}(n)=[x^M+(-1)^M(1-x)^M]^4$ with $x=[1+\mathbf s^*(\theta_0)\cdot\mathbf s^*(\theta_0+n\alpha)]/2$. Since the torus stays away from $-\mathbf s^*(\theta_0)$, the two differ by less than $5\times10^{-4}$ for $L=16$.}.
	
	The overlap $v(n)$ carries the quasiperiodic information. At the quasi-returns one has $v\lesssim 1$, while the exact returns of a periodic orbit give $v=1$. Geometrically, the longer the torus curve, the smaller the fraction of drive phases at which $v$ is appreciable. The exponent $L$ further penalizes the quasi-returns, such that within this estimate quasiperiodic scarring disappears for $L\to \infty$. We define the mean waiting time $\tau$ between near-returns by the time average of the overlap, $1/\tau=\overline{v(n)}$. If the exponents are small on this time scale, we may replace $v(n)$ by $1/\tau$,
	\begin{equation}
		f_{\rm QP}\simeq\frac{1}{\tau}\int_{-\infty}^{\infty}dt\,\prod_{j}\frac{1}{\cosh(\lambda_{j}t)}.
		\label{eq:heller_slow}
	\end{equation}
	For a single mode, this gives $f_{\rm QP}\simeq\pi/(\lambda\tau)$, generalizing the periodic-orbit result. Scarring due to quasiperiodic orbits thus requires a small instability over $\tau$ steps. For our chosen numerical parameters, this approximation is well justified within a few percent. At fixed instability, scarring is weaker than for a periodic orbit that returns after every step. The precession angle $\Omega$ enters only through the exponents, which matters near resonances (see below). An important assumption behind Eq.~\eqref{eq:heller_f} is that the initial state is aligned with the stable and unstable directions. For the IS$^*$ product state this holds only approximately~\cite{pizzi_genuine_2025}, so that $f_{\rm QP}$ is expected to overestimate its enhancement. We compare the scar factor, Eq.~\eqref{eq:heller_f}, with the quantum many-body dynamics in Sec.~\ref{sec:mb_heller}.
	
	\begin{figure*}[t!]
		\centering
		\includegraphics[width=\textwidth]{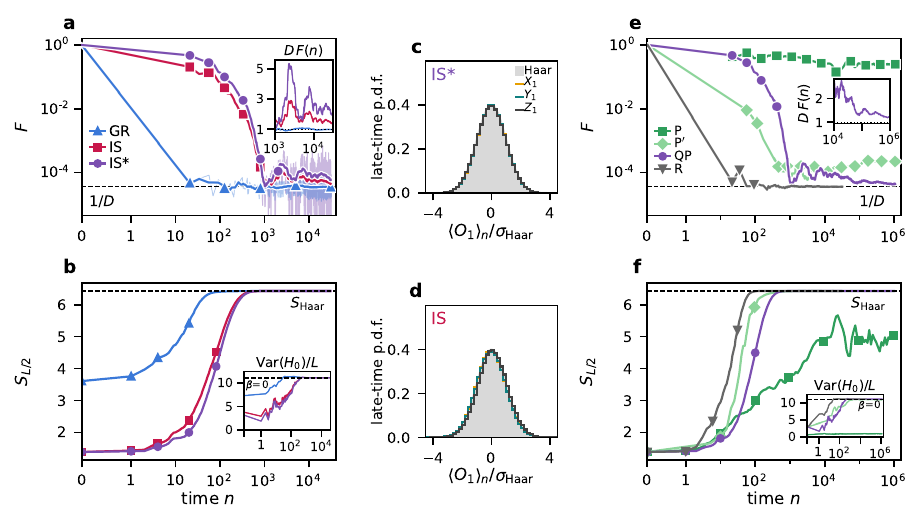}
		\caption{Many-body dynamics. \textbf{a} Fidelity at the times when the drive phase returns close to its initial value. Solid: running mean. Violet: IS$^*$; red: IS states near IS$^*$. Inset: fidelity in units of the inverse Hilbert-space dimension $1/D$. \textbf{b} Half-chain entanglement. Inset: the energy variance of the drive-averaged Hamiltonian reaches its infinite-temperature value ($\beta=0$).
			\textbf{c}, \textbf{d} Late-time distributions of single-site observables for IS$^*$ and nearby IS states. Gray: Haar. \textbf{e}, \textbf{f} Fidelity at the return times and entanglement of IS$^*$ under periodic with $b=0$ (P), periodic rational-approximant with $\alpha\to3/5$ (P$'$), quasiperiodic (QP) and random (R) drives. Dashed: infinite temperature. Parameters: $L=20$; late times $n\in[10^4,10^6]$ (\textbf{c}), $[1.5\times10^4,3\times10^4]$ (\textbf{d}); return times $\Vert n\alpha\Vert<\alpha^6/2$; IS: 10 directions within $0.15\pi$ of $\mathbf s^*(\theta_0)$; GR, R: 10 each.}
		\label{fig:overview}
	\end{figure*}
	
	\section{Many-body dynamics}
	\label{sec:mb}
	
	\begin{figure*}[t]
		\centering
		\includegraphics[width=\textwidth]{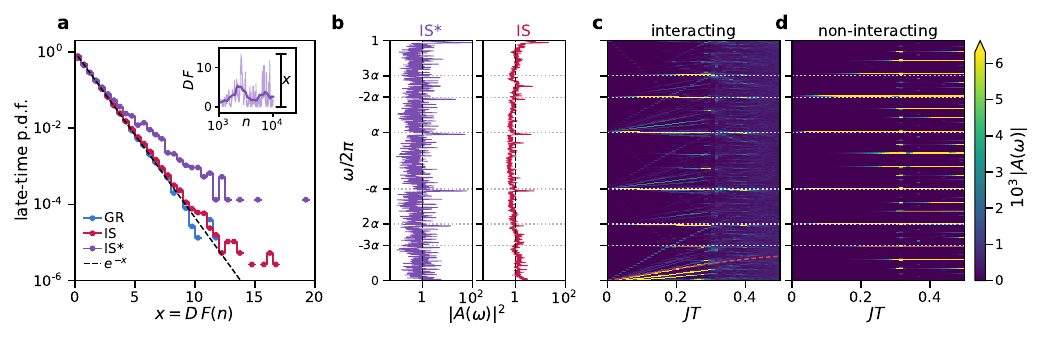}
		\caption{Return amplitude. \textbf{a} Late-time distribution of the return probability, in units of $1/D$, for IS$^*$, other IS states and GR. Dashed: Porter--Thomas distribution. Inset: fidelity fluctuations at return times. \textbf{b} Fourier spectrum of the return amplitude for IS$^*$ and other IS states, in units of the structureless value $|A(\omega)|^2=1/(DN_{\rm eff})$ of a random return amplitude, with $N_{\rm eff}=(\sum_n w_n)^2/\sum_n w_n^2$. Dashed: structureless value. Dotted: drive harmonics. \textbf{c}, \textbf{d} Fourier spectrum of IS$^*$ versus the drive period for the interacting chain (\textbf{c}) and for the chain without the Ising coupling (\textbf{d}), where the return amplitude is $|a(n)|^L$ with $a(n)$ the return amplitude of a single spin in the torus state. White dashed: drive harmonics. Red dashed: $\omega=\Omega/2$, with $\Omega$ the numerical precession angle. Parameters: $L=20$, $n\in[1.5\times10^4,3\times10^4]$; IS: 50 random directions; spectra averaged over 10 bins; \textbf{c}, \textbf{d}: $L=16$, $n\le10^4$.}
		\label{fig:return}
	\end{figure*}
	
	\subsection{Numerical results}
	
	We now ask whether the classical IS configurations leave an imprint on the quantum dynamics for spin $1/2$. We first investigate the fidelity
	\begin{equation}
		F(n)=\left|\braket{\psi(0)|\psi(n)}\right|^2
		\label{eq:fidelity}
	\end{equation}
	evaluated at the return times. As a benchmark, we probe generic random (GR) product states. Their fidelity quickly relaxes to the random value $1/D$, signaling a complete loss of memory [Fig.~\ref{fig:overview}a]. In contrast, the IS states of Eqs.~\eqref{eq:IS_state} and~\eqref{eq:ISstar_state} show a long-lived transient of several hundred drive periods [Fig.~\ref{fig:overview}a]. At long times, they eventually relax, but the fidelity of IS$^*$ remains visibly above $1/D$. At the return times, it is enhanced by a factor of about two compared to GR states [inset of Fig.~\ref{fig:overview}a]. This average enhancement is comparable in magnitude to that in Floquet systems~\cite{schmid_genuine_2026}. Other IS states with directions close to the torus state show a weaker but still visible enhancement [inset of Fig.~\ref{fig:overview}a]. The enhancement thus extends over a manifold of states.
	
	In Hamiltonian and Floquet systems, genuine scarring shows up as anomalously large fluctuations of the overlaps with the eigenstates~\cite{pizzi_genuine_2025,schmid_genuine_2026}. Since quasiperiodic systems do not have a Floquet spectrum, we instead probe the temporal fluctuations of the return probability, which serves as a dynamical proxy for these overlaps. For a state without memory of its initial condition, the return amplitude $A(n)=\braket{\psi(0)|\psi(n)}$ behaves as a random complex Gaussian variable, so that $x_n=DF(n)$ follows the Porter--Thomas distribution $e^{-x}$. The GR states are consistent with this random expectation over the whole range of $x$ [Fig.~\ref{fig:return}a]. The IS$^*$ state instead has a heavy tail: large returns occur orders of magnitude more often than for a random state. Other IS states deviate only in the far tail.
	
	To reveal how the drive organizes the large returns in time, we compute the Fourier transform
	\begin{equation}
		A(\omega)=\frac{\sum_n w_n e^{-i\omega n}A(n)}{\sum_n w_n},
		\label{eq:fourier}
	\end{equation}
	where a Hann window $w_n$ over $0\le n\le N$ keeps the sharp lines from leaking into the background. The spectrum [Fig.~\ref{fig:return}b] consists of sharp lines close to the drive harmonics $2\pi k\alpha$ on top of a structureless background. All lines are displaced from the harmonics by a common small offset. The lines are strongest for IS$^*$ and weaker for the Bloch-sphere average of other IS states. For GR states, the spectrum is featureless. The scar itself is thus quasiperiodic in time. Without the Ising coupling, the return amplitude of the unprojected IS$^*$ reduces to $|a(n)|^L$, with $a(n)$ the return amplitude of a single spin in the torus state [Fig.~\ref{fig:return}d]. Its lines sit exactly at the drive harmonics, since the phases of the two sublattices cancel. The common offset is thus caused by the interactions, which at small $JT$ also add lines at the harmonics shifted by $\Omega/2$ [Fig.~\ref{fig:return}c].
	
	To see the influence of the classical dynamics on the quantum state directly, we follow Ref.~\cite{pizzi_genuine_2025} and project the evolved state onto the IS states of all directions $\mathbf n$ on the Bloch sphere. This gives the long-time projection
	\begin{equation}
		\bar Q(\mathbf n)=\overline{\left|\braket{\mathbf n,\mathbf n,-\mathbf n,-\mathbf n,\dots|\psi(n)}\right|^2},
		\label{eq:Qbar}
	\end{equation}
	where the bar denotes the average over late times. For IS$^*$, $\bar Q$ is clearly enhanced along the torus $\pm\mathbf s^*(\theta)$ [Fig.~\ref{fig:concept}c]. The system is thus more likely to be found on the unstable torus orbit it started from, even after thermalization (see below).
	
	\begin{figure*}[t]
		\centering
		\includegraphics[width=\textwidth]{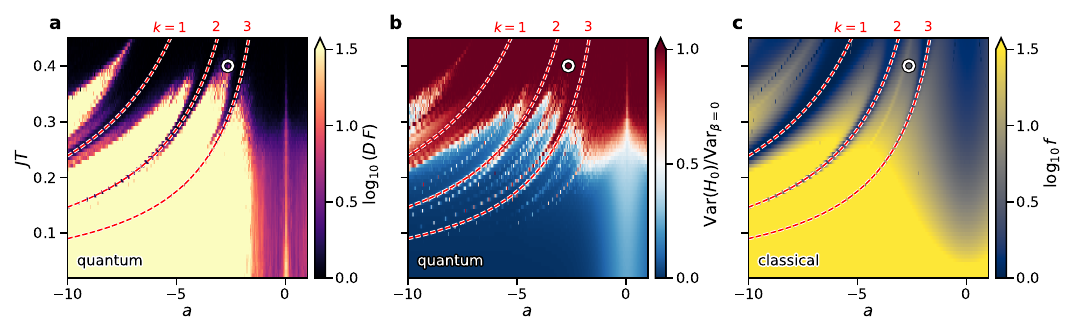}
		\caption{Scar map of the quasiperiodic drive for the IS$^*$ state. \textbf{a} Late-time fidelity in units of $1/D$. \textbf{b} Late-time energy variance in units of its infinite-temperature value. \textbf{c} Classical scar factor $f_{\rm QP}$ of the IS torus. Red dashed lines: resonances $k=1,2,3$, at which the approximate precession angle of Appendix~\ref{app:Omega} matches a drive harmonic. Circle: parameters of Figs.~\ref{fig:overview} and~\ref{fig:return}. Parameters: $L=16$, $n\in[5\times10^3,10^4]$.}
		\label{fig:scar_map}
	\end{figure*}
	
	This late-time enhancement coexists with complete thermalization and conventional signatures of quantum chaos~\cite{deutsch_quantum_1991,srednicki_chaos_1994,dalessio_quantum_2016}, which we characterize dynamically. First, we compute the von Neumann entanglement entropy
	\begin{equation}
		S_{L/2}(n)=-\Tr\big[\rho_{L/2}(n)\ln\rho_{L/2}(n)\big],
		\label{eq:entropy}
	\end{equation}
	with the half-chain reduced density matrix $\rho_{L/2}$. It approaches the Haar value of the symmetry sector for all considered initial product states [Fig.~\ref{fig:overview}b]. IS$^*$ and nearby IS states reach it markedly later than the GR states, consistent with the transient enhancement of the fidelity. Second, we test the dynamical typicality of local observables~\cite{bartsch_dynamical_2009}. For local observables, a thermalizing state should be indistinguishable from a Haar-random state. For $O=\sum_jO_j/L$ with $O_j=X_j,Y_j,Z_j$, which are traceless in the sector, this predicts the temporal fluctuations
	\begin{equation}
		\sigma_{\rm Haar}^2=\frac{\Tr_s(O^2)}{D(D+1)}\sim\frac{1}{LD},
		\label{eq:sigma_haar}
	\end{equation}
	where $\Tr_s$ is the trace over the sector. At late times, the single-site observables of IS states are distributed as for a typical state of the sector [Figs.~\ref{fig:overview}c and~d]. Local observables thus thermalize, while the fidelity of IS$^*$, a global product observable, remains enhanced. Third, we quantify heating via the drive-averaged Hamiltonian $H_0=\sum_j(Z_jZ_{j+1}+h_xX_j+aZ_j)$. Since the mean energy of an IS state vanishes, we use the energy variance
	\begin{equation}
		\mathrm{Var}_{\psi(n)}(H_0)=\langle H_0^2\rangle_{\psi(n)}-\langle H_0\rangle_{\psi(n)}^2,
		\label{eq:var}
	\end{equation}
	which directly probes whether the state reaches infinite temperature. Complete heating corresponds to the infinite-temperature value $\Tr_s(H_0^2)/D-\left(\Tr_s H_0/D\right)^2$. The energy variance of IS$^*$ reaches this value [inset of Fig.~\ref{fig:overview}b], again markedly later than for the GR states. In the Floquet case, scarring was attributed to the incomplete heating of IS states, described by a diagonal ensemble at a lower effective temperature~\cite{schmid_genuine_2026}. Here, in contrast, the scarred state heats completely. We attribute this difference to following a single IS$^*$ state, whereas Ref.~\cite{schmid_genuine_2026} averaged over IS states and the Floquet spectrum.
	
	To put the quasiperiodic drive into context, we compare its scars with periodic and random drive protocols [Figs.~\ref{fig:overview}e and~f]. Under the random drive (R), with independent random drive phases $\theta_n$, the fidelity of IS$^*$ relaxes to the featureless value $1/D$, while the state heats to infinite temperature. Under the periodic drive (P, $b=0$), initialized in its own IS$^*$ state, the fidelity stays orders of magnitude above $1/D$ up to the longest times for the chosen parameters. This is consistent with an entanglement below the Haar value and with incomplete heating. The rational approximant (P$'$, $\alpha\to3/5$) is again a Floquet drive, but shows yet another behavior. Its fidelity first drops close to $1/D$. It then grows back to the infinite-time value of its Floquet spectrum, a few times $1/D$, although the state heats completely. The quasiperiodic drive (QP) lies between the random and the periodic drive. The IS$^*$ state heats completely, as under the random drive, but the excess of its fidelity decays only slowly over the accessible times.
	
	To see how special the parameters of Figs.~\ref{fig:overview} and~\ref{fig:return} are, we map the late-time fidelity of IS$^*$ over the plane of the static field $a$ and the drive period [Fig.~\ref{fig:scar_map}a]. The enhancement is large in a region at small $JT$ and, in the heating regime, in tongues bounded by resonance lines, where $\Omega$ matches a drive harmonic, $\Omega=2\pi\|k\alpha\|$. We draw these lines with $\Omega_0$ of Eq.~\eqref{eq:Omega0} (Appendix~\ref{app:Omega}). At small $JT$ the energy is approximately conserved [Fig.~\ref{fig:scar_map}b] and the large enhancement is that of a nonheating state.
	The classical many-body scar factor $f_{\rm QP}$ of Eq.~\eqref{eq:heller_f}, computed from the classical dynamics alone, reproduces the resonance structure in the heating regime [Fig.~\ref{fig:scar_map}c]: there, the quantum scar map is organized by the stability and the returns of the classical quasiperiodic orbit.
	
	\subsection{Comparison with the semiclassical scar factor}
	\label{sec:mb_heller}
	
	\begin{figure}[t]
		\centering
		\includegraphics[width=\columnwidth]{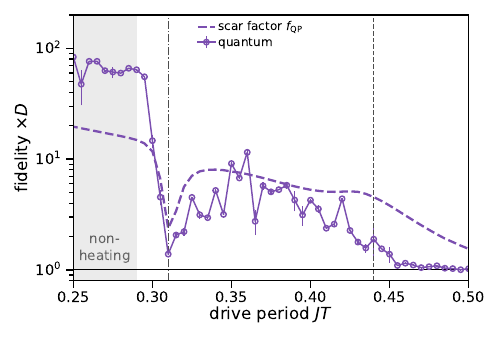}
		\caption{Late-time return probability of IS$^*$ (symbols) vs.~semiclassical scar factor $f_{\rm QP}$. Gray: non-heating regime. Vertical lines: resonances $\Omega=2\pi\Vert3\alpha\Vert$ (dash-dotted) and $2\Omega=2\pi\alpha^2$ (dashed). Error bars indicate half the difference between two Fibonacci sub-windows. Parameters: $L=12$, $n\in[17711,28657)$.}
		\label{fig:heller_cut}
	\end{figure}
	
	We compare the late-time fidelity with the scar factor quantitatively along a cut through the scar map at fixed static field [Fig.~\ref{fig:heller_cut}]. In the heating regime, $f_{\rm QP}$ reproduces the dependence on the drive period: both drop sharply at the resonance $\Omega=2\pi\Vert3\alpha\Vert$, where the Lyapunov exponents of the torus spike, recover above it, and decay towards the random value near the parametric resonance $2\Omega=2\pi\alpha^2$. The scar factor thus captures the scar qualitatively and exceeds the quantum value by a factor of about $1.7$, consistent with a product state that is not aligned with the stable and unstable directions. In the non-heating regime, the quantum fidelity instead lies above $f_{\rm QP}$. There, energy is approximately conserved, the state explores only its energy shell, and the random reference is the inverse shell dimension rather than $1/D$.
	
	\begin{figure}[t]
		\centering
		\includegraphics[width=\columnwidth]{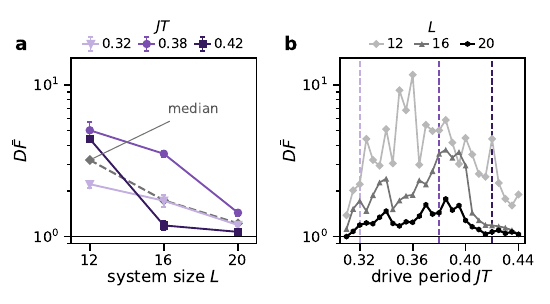}
		\caption{System-size dependence of the late-time fidelity of IS$^*$ in the heating regime. \textbf{a} Fidelity in units of $1/D$ versus system size at three drive periods. Gray dashed: median over the heating regime $0.31\leq JT\leq0.44$. Error bars indicate half the difference between the two halves of the late-time window. \textbf{b} Fidelity in units of $1/D$ versus drive period. Dashed: drive periods of \textbf{a}. Parameters: $n\in[1.5\times10^4,3\times10^4]$.}
		\label{fig:size}
	\end{figure}
	
	The fidelity enhancement decreases with system size [Fig.~\ref{fig:size}a]. As $L$ grows, the late-time fidelity approaches the random value $1/D$ throughout the heating regime [Fig.~\ref{fig:size}b]. This is qualitatively consistent with the scar factor, which also decreases with $L$ since every additional spin adds unstable modes and narrows the return window. The same growth of the number of unstable modes limits scarring on unstable periodic orbits in many-body spin systems~\cite{pizzi_genuine_2025}.
	
	\section{Conclusion}
	\label{sec:conclusion}
	
	We have shown that an unstable quasiperiodic orbit scars the quantum dynamics of a chaotic, quasiperiodically driven spin chain, without relying on eigenstates or periodic orbits. Although the scarred state heats to infinite temperature, its fidelity remains enhanced and peaks at the near-returns of the drive phase. Quasiperiodic scarring persists up to the largest system size we simulate, $L=20$, but weakens with $L$, qualitatively consistent with our semiclassical estimate, which predicts that it vanishes for $L\to\infty$. A similar thermodynamic instability has been suggested for other instances of many-body scarring~\cite{lin_slow_2020,khemani_signatures_2019}.
	
	Natural questions for future work concern the fate of genuine scarring under other aperiodic drives~\cite{zhou_emergent_2026,zhao_random_2021,mori_rigorous_2021} and its relation to conventional quantum many-body scars in driven systems. More broadly, our results shed light on quantum--classical correspondence and quasi-returns in the absence of temporal periodicity.

	\begin{acknowledgments}
		H.S. thanks J.~Knolle for independently raising the question of quasiperiodic scarring. We thank him, and A.~Pizzi for discussions.

		\textit{Use of AI tools. ---} Claude Code (Opus 5.5) was used to assist with algebraic checks, code development, literature review, and language editing. All AI-assisted material was reviewed and revised by the authors, who take full responsibility for the content.
	\end{acknowledgments}
	
	\appendix
	
	\section{Leading-order precession angle}
	\label{app:Omega}
	
	We derive Eq.~\eqref{eq:Omega0} for the precession angle of the single-spin rotation of Eq.~\eqref{eq:Q}, together with its first correction. We are interested in the case when $h_xT$ and $aT$ are small but $bT$ is not. We therefore first remove the drive term by a frame that rotates about the $z$-axis by a periodic angle $G(\theta)$. Since rotations about the same axis commute, the drive term drops out if we choose
	\begin{equation}
		G(\theta+\alpha)-G(\theta)=bT\cos2\pi\theta.
		\label{eq:app_G_eq}
	\end{equation}
	This is solved by $G(\theta)=A\sin(2\pi\theta-\pi\alpha)$ with $A=bT/(2\sin\pi\alpha)$. In this frame, the single-spin rotation becomes
	\begin{equation}
		\mathbf R_z[-G(\theta+\alpha)]\,\mathbf Q(\theta)\,\mathbf R_z[G(\theta)]=\mathbf R_{\hat{\mathbf x}(\theta)}[h_xT]\,\mathbf R_z[aT],
		\label{eq:app_rot}
	\end{equation}
	a rotation by $aT$ about $z$ followed by a rotation by $h_xT$ about the axis $\hat{\mathbf x}(\theta)=\mathbf R_z[-G(\theta+\alpha)]\,\hat{\mathbf x}$. The strong drive thus enters only through the amplitude by which this axis wobbles in the plane. Since the frame is periodic, it does not shift the precession angle.
	
	We expand the wobbling axis into its average and harmonics of the drive,
	\begin{align}
		\hat{\mathbf x}(\theta)={}&J_0(A)\,\hat{\mathbf x}-2J_1(A)\sin(2\pi\theta+\pi\alpha)\,\hat{\mathbf y}
		\notag\\
		&+2J_2(A)\cos(4\pi\theta+2\pi\alpha)\,\hat{\mathbf x}-\dots,
		\label{eq:app_harmonics}
	\end{align}
	where $J_k$ is the $k$-th order Bessel function. To first order in $h_xT$ and $aT$, we only take the average in Eq.~\eqref{eq:app_harmonics}. This is valid away from the resonance, $2\pi k\alpha\pm\Omega\approx 0$ mod $2\pi$. In this case, the spin feels only the averaged rotation $\mathbf R_x[J_0(A)\,h_xT]\,\mathbf R_z[aT]$. The corresponding precession frequency $\Omega_0$ can be calculated via the trace of the corresponding $SU(2)$ product,
	\begin{equation}
		\tfrac12\Tr\big(e^{-iJ_0(A)h_xTX/2}e^{-iaTZ/2}\big)=\cos\frac{J_0(A)h_xT}{2}\cos\frac{aT}{2},
	\end{equation}
	producing Eq.~\eqref{eq:Omega0}.
	
	\section{Derivation of the transverse Lyapunov exponent}
	\label{app_lyapunov}
	
	We write $\mathbf s_j(n)=\sigma_j\mathbf s^*(\theta_n)+\delta\mathbf s_j(n)$, with the signs $\sigma_j$ of the $++--$ pattern. Expanding the exchange rotation of Eq.~\eqref{eq:classical_map} to first order in the exchange field gives
	\begin{multline}
		\delta\mathbf s_j(n+1)=\mathbf Q(\theta_n)\Big[\delta\mathbf s_j(n)\\
		+T\sigma_j\,\big(\hat{\mathbf z}\times\mathbf s^*(\theta_n)\big)\,\hat{\mathbf z}\cdot\big(\delta\mathbf s_{j-1}(n)+\delta\mathbf s_{j+1}(n)\big)\Big].
		\label{eq:app_linear}
	\end{multline}
	The first term is the independent precession of each spin. The second term is the shear: the $z$ components of the neighbors switch on an exchange field, which rotates spin $j$ about $\hat{\mathbf z}$.
	
	The spin length is conserved, so the perturbation stays perpendicular to $\mathbf s^*(\theta_n)$. We expand it in the co-moving frame of Eq.~\eqref{eq:comoving}, $\mathbf E(\theta)=(\mathbf e_1,\mathbf e_2,\mathbf s^*)(\theta)$, as $\delta\mathbf s_j=\mathbf E(\theta_n)(\xi_j,0)^T$ with a two-component vector $\xi_j$. With the $z$ components of the transverse frame vectors, $\mathbf p(\theta)=(\mathbf e_1\cdot\hat{\mathbf z},\mathbf e_2\cdot\hat{\mathbf z})^T$, the shear direction becomes $i\sigma_y\mathbf p$ and the exchange field becomes $\mathbf p^T\xi$. Equation~\eqref{eq:app_linear} turns into
	\begin{multline}
		\xi_j(n+1)=\mathbf R[\Omega]\Big[\xi_j(n)\\
		+iT\sigma_j\,\sigma_y\,\mathbf p(\theta_n)\mathbf p^T(\theta_n)\big(\xi_{j-1}(n)+\xi_{j+1}(n)\big)\Big],
	\end{multline}
	where $\mathbf R[\Omega]$ is the $2\times2$ rotation by the precession angle. All dependence on the drive phase now sits in the $2\times2$ matrix $\mathbf p\mathbf p^T$.
	
	The site structure enters only through the matrix $B_{jl}=\sigma_j(\delta_{l,j-1}+\delta_{l,j+1})$. For $L=4M$ sites, its Bloch form with momentum $q=2\pi r/M$ of the four-site unit cell is
	\begin{equation}
		B(q)=\begin{pmatrix}0&1&0&e^{-iq}\\1&0&1&0\\0&-1&0&-1\\-e^{iq}&0&-1&0\end{pmatrix},
	\end{equation}
	with the eigenvalues $\beta_{q,\mu}=\sqrt{2\sin(q/2)}\,e^{i(\pi/4+\mu\pi/2)}$, $\mu=0,\dots,3$. Each eigenvector of $B$, with eigenvalue $\beta$, evolves independently with the $2\times2$ matrices
	\begin{equation}
		\mathbf A_\beta(\theta)=\mathbf R[\Omega]\left[\openone+iT\beta\,\sigma_y\,\mathbf p(\theta)\mathbf p^{T}(\theta)\right],
		\label{eq:2x2cocycle}
	\end{equation}
	and the transverse Lyapunov exponents are
	\begin{equation}
		\lambda_{q,\mu}=\lim_{N\to\infty}\frac1N\log\big\Vert\mathbf A_{\beta_{q,\mu}}(\theta_{N-1})\cdots\mathbf A_{\beta_{q,\mu}}(\theta_0)\big\Vert.
	\end{equation}
	The largest of them is the Lyapunov exponent $\lambda$ of the torus. The exponents do not change if the frame $\mathbf E(\theta_n)$ is replaced by any frame obtained from it by a rotation about $\mathbf s^*$, e.g., the frame transported along the orbit by $\mathbf Q$, in which $\mathbf R[\Omega]$ drops out. Computing them therefore does not require reducibility.
	
	The shear matrix $X=iT\beta\,\sigma_y\mathbf p\mathbf p^T$ squares to zero, since $\mathbf p^T\sigma_y\mathbf p=0$. Hence $\det\mathbf A_\beta=1$, and the two exponents of each mode have equal size and opposite sign. Since $\mathbf R[\Omega]$, $i\sigma_y$ and $\mathbf p$ are real, the modes $\mu=0,3$ and $\mu=1,2$, whose $\beta$ are complex conjugate, have equal exponents, which form the branches $\lambda_{q,1}$ and $\lambda_{q,2}$ of Fig.~\ref{fig:decorrelator}c. At $q=0$ all $\beta$ vanish and the mode only precesses.
	
	For a small drive period, the shear per step is small, and the precession averages out the part of $\mathbf p\mathbf p^T$ that depends on the direction in the transverse plane. Only its average weight $\langle|\mathbf p|^2\rangle_\theta=\langle1-(s^*_z)^2\rangle_\theta$ survives, which shifts the precession angle by an imaginary amount. To leading order in $T$, all four modes then share the exponent
	\begin{equation}
		\lambda(q)\simeq\frac{T}{2}\sqrt{\sin\frac{q}2}\;\big\langle1-(s^*_z)^2\big\rangle_\theta,
		\label{eq:lambda_first_order}
	\end{equation}
	the product of the interaction strength per step, a factor from the mode structure, and the transverse weight along $z$, averaged over the torus. The two branches of Fig.~\ref{fig:decorrelator}c split at higher order in $T$, symmetrically about Eq.~\eqref{eq:lambda_first_order}. The averaging fails where twice the precession angle matches a drive harmonic.
	
	\section{Scar factor of a quasiperiodic orbit}
	\label{app:heller}
	
	We follow the wave-packet argument of Ref.~\cite{kaplan_heller_measuring_1998} for a single mode of a quasiperiodic orbit. Near the invariant torus of Eq.~\eqref{eq:torus}, each step advances the drive phase by $\alpha$. We choose the unstable and stable directions of the mode in the co-moving frame of Eq.~\eqref{eq:comoving} as the coordinates $q$ and $p$. The linearized classical evolution is given by the map
	\begin{equation}
		q\to e^{\lambda}q,\qquad p\to e^{-\lambda}p,
		\label{eq:app_lin_map}
	\end{equation}
	which stretches $q$ and compresses $p$. We assume that the Lyapunov exponent $\lambda$ (Appendix~\ref{app_lyapunov}) does not depend on the drive phase.
	
	We initialize the quantum evolution in a Gaussian wave packet centered on the torus state $\mathbf s^*(\theta_0)$,
	\begin{equation}
		a_\sigma(q)=\left(\frac{1}{\pi\sigma^2\hbar}\right)^{1/4}e^{-q^2/2\sigma^2\hbar}.
	\end{equation}
	For times shorter than the Ehrenfest time $n_E\sim\ln D/\lambda$, the wave packet follows the classical evolution. It moves along the torus while its transverse width stretches to $\sigma e^{\lambda n}$. The overlap with the initial state factorizes into a part along the torus and the transverse Gaussian overlap of widths $\sigma$ and $\sigma'=\sigma e^{\lambda n}$, $\sqrt{2\sigma\sigma'/(\sigma^2+\sigma'^2)}=1/\sqrt{\cosh(\lambda n)}$. The width of the Gaussian $\sigma$ drops out. For a quasiperiodic orbit with two incommensurate frequencies $\omega_{1,2}$, the autocorrelation takes the general form
	\begin{equation}
		A_{\rm lin}(n)=\frac{1}{\sqrt{\cosh(\lambda n)}}\sum_{n_1,n_2}a_{n_1n_2}\,e^{-i(n_1\omega_1+n_2\omega_2)n},
		\label{eq:app_Alin_general}
	\end{equation}
	with amplitudes $a_{n_1n_2}$ that sum to one. For the torus state, we have $\omega_1=\Omega/2$ and $\omega_2=2\pi\alpha$ with a single carrier $n_1=1$,
	\begin{equation}
		A_{\rm lin}(n)=\frac{e^{-i\Omega n/2}\,c(\theta_0+n\alpha)}{\sqrt{\cosh(\lambda n)}},
		\label{eq:app_Alin_torus}
	\end{equation}
	where $c(\theta)=\langle \mathbf s^*(\theta_0)\,|\,\mathbf s^*(\theta)\rangle$. Its Fourier coefficients $c_{n_2}$ give the amplitudes $a_{1,-n_2}=c_{n_2}e^{2\pi in_2\theta_0}$.
	
	Beyond the Ehrenfest time, the packet leaves the linear region. Returns along homoclinic orbits then act as random amplitudes $A_{\rm rnd}(m)$ of zero mean and variance $1/D$, each followed by the linear evolution
	\begin{equation}
		A(n)=\sum_mA_{\rm rnd}(m)\,A_{\rm lin}(n-m).
	\end{equation}
	This step uses only the short-time autocorrelation and no eigenstates, so it remains valid for the quasiperiodic drive. Averaged over long times, the return probability becomes
	\begin{align}
		\overline{|A(n)|^2}&=\frac{\kappa}D\sum_m|A_{\rm lin}(m)|^2
		\notag\\
		&=\frac{\kappa}D\sum_m\frac{\big|\sum_{n_1,n_2}a_{n_1n_2}e^{-i(n_1\omega_1+n_2\omega_2)m}\big|^2}{\cosh(\lambda m)},
		\label{eq:app_KH_exact}
	\end{align}
	where $\kappa$ is the late-time return probability of a random state in units of $1/D$. The lines of a quasiperiodic orbit come arbitrarily close in frequency, so that individual cross terms need not be small. If the near-returns are frequent on the time scale $1/\lambda$, i.e., $\lambda\tau\ll1$ with the mean waiting time $\tau$ of Sec.~\ref{sec:heller}, the cross terms nevertheless average out in the sum over all lines. With $\sum_m1/\cosh(\lambda m)\simeq\pi/\lambda$, one finds
	\begin{equation}
		\overline{|A(n)|^2}\simeq\frac{\pi \kappa}{\lambda D}\sum_{n_1,n_2}|a_{n_1n_2}|^2 .
		\label{eq:app_KH_general}
	\end{equation}
	The periodic-orbit enhancement $\pi/\lambda$ is thus divided by the effective number of populated lines, $1/\sum|a_{n_1n_2}|^2$. For the torus state, Eq.~\eqref{eq:app_Alin_torus} gives
	\begin{equation}
		\overline{|A(n)|^2}=\frac{\kappa}D\sum_m\frac{v_0(m)}{\cosh(\lambda m)},
		\label{eq:app_KH}
	\end{equation}
	with $v_0(m)=|c(\theta_0+m\alpha)|^2$. By Parseval's theorem, $\sum_{n_2}|c_{n_2}|^2=\int_0^1|c(\theta)|^2d\theta$ is the time average $1/\tau$ of $v_0$, so that Eq.~\eqref{eq:app_KH_general} gives $\pi \kappa/(\lambda D\tau)$. For the IS$^*$ state of $L$ spins, $v_0$ becomes the many-body overlap $v$ of Eq.~\eqref{eq:gL}. With $\kappa=1$ for the quasiperiodic drive, this is $f_{\rm QP}\simeq\pi/(\lambda\tau)$ of Eq.~\eqref{eq:heller_slow}.
	
	\bibliographystyle{apsrev4-2}
	\bibliography{bibliography}
	
\end{document}